%% file: frontiers.tex
\documentclass[utf8]{FrontiersinHarvard} 

\usepackage{url,hyperref,microtype,subcaption} 
\usepackage[onehalfspacing]{setspace}
\usepackage{aas_macros}

\usepackage{booktabs}
\usepackage{tabularx}
\usepackage{array}

\def\firstAuthorLast{Ke Fang} 
\def\Authors{Ke Fang\,$^{1,*}$}
\def\Address{$^{1}$ Department of Physics, Wisconsin IceCube Particle Astrophysics Center, University of Wisconsin, Madison, WI, 53706 }
\def\corrAuthor{Ke Fang}

\def\corrEmail{kefang@physics.wisc.edu}

\begin{document}
\onecolumn
\firstpage{1}

\title[Galactic Neutrinos]{High Energy Neutrinos from the Milky Way} 

\author[\firstAuthorLast ]{\Authors} 
\address{} 
\correspondance{} 

\extraAuth{}

\maketitle

\begin{abstract}

\section{}
We review recent observations of high-energy neutrino emission from the Galactic plane, exploring how these findings advance our understanding of the Milky Way and raise new questions about particle acceleration and transport in our Galaxy. We highlight the striking contrast between the neutrino sky, where Galactic emission is subdominant, and the electromagnetic sky, where the Milky Way is a prominent source across nearly the entire spectrum. We examine the potential contributions to Galactic neutrino emission from diffuse cosmic-ray interactions and individual astrophysical sources. We further explore models of Galactic neutrino sources, considering both steady and transient populations, and discuss the prospects for identifying individual neutrino emitters with future observatories and multi-messenger approaches. Finally, we highlight the vast discovery potential of Galactic neutrino astronomy, from identifying PeVatrons and distinguishing hadronic from leptonic gamma-ray sources to uncovering particle acceleration in environments opaque to high-energy gamma rays.
\tiny
\end{abstract}

\section{Neutrino Observations}

The Milky Way has long been expected to be a  multi-messenger emitter, producing both electromagnetic radiation and neutrinos. However, it was only recently that high-energy neutrinos were observed from our Galaxy. These observations have established the Milky Way as a   multi-messenger source, adding it to the growing list of astrophysical sources observed through multiple messengers, including the Sun, SN 1987A, and GW170817.

\begin{figure}[h!]
\begin{center}
\includegraphics[width=0.44\linewidth]{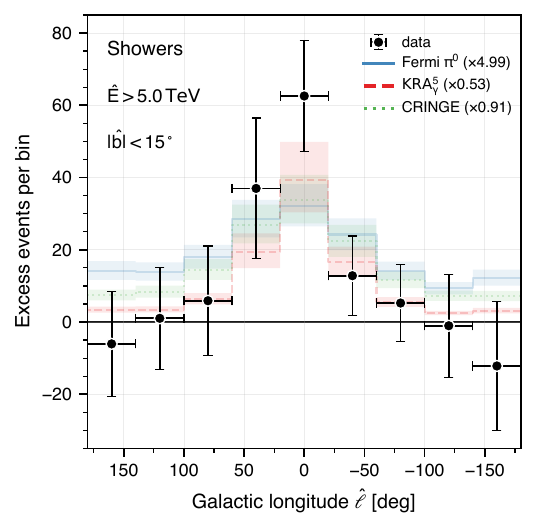}
\includegraphics[width=0.55\linewidth]{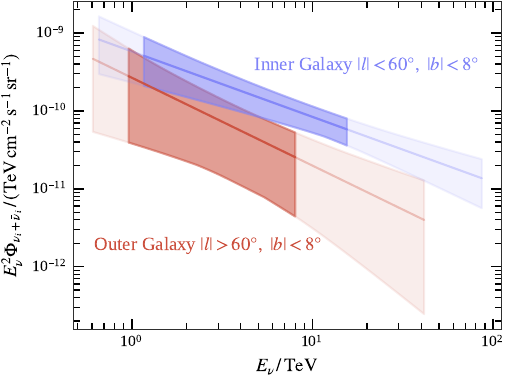}
\end{center}
\caption{\label{fig:nu_SED} {\bf Left:} (from \citet{IceCube:2026plr}) Background-subtracted shower event counts as a function of Galactic longitude (black data points), compared with the signal expectations from three spatial templates (see Section~\ref{subsec:diffModels}) scaled to their best-fit normalizations obtained from the likelihood analysis. The shaded bands indicate the corresponding $1\,\sigma$ uncertainties in the normalizations. 
{\bf Right:} (from \citet{IceCube:2026hqk}) Per-flavor neutrino energy intensity in the inner (blue, $|l|\leq 60^\circ$, $|b|<8^\circ$) and outer (red, $|l|\geq 60^\circ$, $|b|<8^\circ$) Galaxy measured using IceCube cascade events. The solid lines denote the best-fit fluxes, and the surrounding bands indicate the 68\% confidence regions. The dark (light) shaded regions indicate the 68\% (95\%) sensitive energy ranges. 
}
\end{figure}

High-energy neutrinos from the Galactic plane were first identified in 2023 by the IceCube Observatory using ten years of cascade data \citep{IceCubeGP} and more recently at $>5\sigma$ significance using a combined dataset of cascades and tracks collected over 12 years \citep{IceCube:2026plr}. Both analyses employ templates of Galactic diffuse neutrino emission to model the spatial and energy distributions of the signal. Furthermore, the more recent analysis showed that the signal is dominated by the inner Galaxy, defined as $|l|\leq 20^\circ$ and $|b|\leq 15^\circ$, as illustrated in the left panel of Figure~\ref{fig:nu_SED}.

A separate, model-independent analysis was also performed using the ten-year cascade sample to measure the neutrino intensity in multiple regions along the Galactic plane \citep{IceCube:2026hqk}. At 5~TeV, the neutrino intensity in the inner Galactic region ($|l|\leq 60^\circ$, $|b|<8^\circ$) is approximately five times that in the outer Galactic plane ($|l|\geq 60^\circ$, $|b|<8^\circ$), as shown in the right panel of Figure~\ref{fig:nu_SED}.  

Searches for Galactic neutrinos have also been carried out using underwater neutrino detectors. A search using the full, final 15-year ANTARES sample of upgoing neutrino events yielded upper limits consistent with the IceCube measurements obtained using Galactic diffuse neutrino emission templates, as well as a hint of neutrino emission at $1.9\,\sigma$ significance from the Galactic Ridge, defined as $|l|\leq 30^\circ$ and $|b|\leq 2^\circ$ \citep{ANTARES:2022izu, ANTARES:2025wvi}. A search using the first two years of KM3NeT/ARCA data yielded an upper limit on the Galactic Ridge diffuse neutrino flux that does not yet constrain the flux inferred by ANTARES and remains above the IceCube diffuse neutrino flux scaled to the same region \citep{KM3NeT:2026omo}. Finally, a search for Galactic neutrinos using cascade events with estimated neutrino energies above 200~TeV, detected by the partially deployed Baikal Gigaton Volume Detector (GVD) over six years of operation, found an excess of events over the expected background at low Galactic latitudes ($|b|\leq 10^\circ$) with a significance of $2.5\,\sigma$ \citep{Baikal-GVD:2024kfx}. The corresponding neutrino flux is consistent with that inferred from Tibet AS$\gamma$ observations but exceeds the flux inferred from LHAASO measurements (see Section~\ref{subsec:gamma}).

The first detection of high-energy neutrino emission from the Milky Way raises two fundamental scientific questions:

\begin{itemize}
    \item What can we learn about the Milky Way's past activity and the history of its neutrino emission?
   \item Are there individual neutrino emitters in the Galaxy, or are Galactic neutrinos predominantly produced by diffuse cosmic-ray interactions?
\end{itemize}

Below, we address these two questions in Sections~\ref{sec:dessert} and \ref{sec:GP}, respectively.

\section{Milky Way as a neutrino source}\label{sec:dessert}

\begin{figure}[t]
\begin{center}
\includegraphics[width=0.6\linewidth]{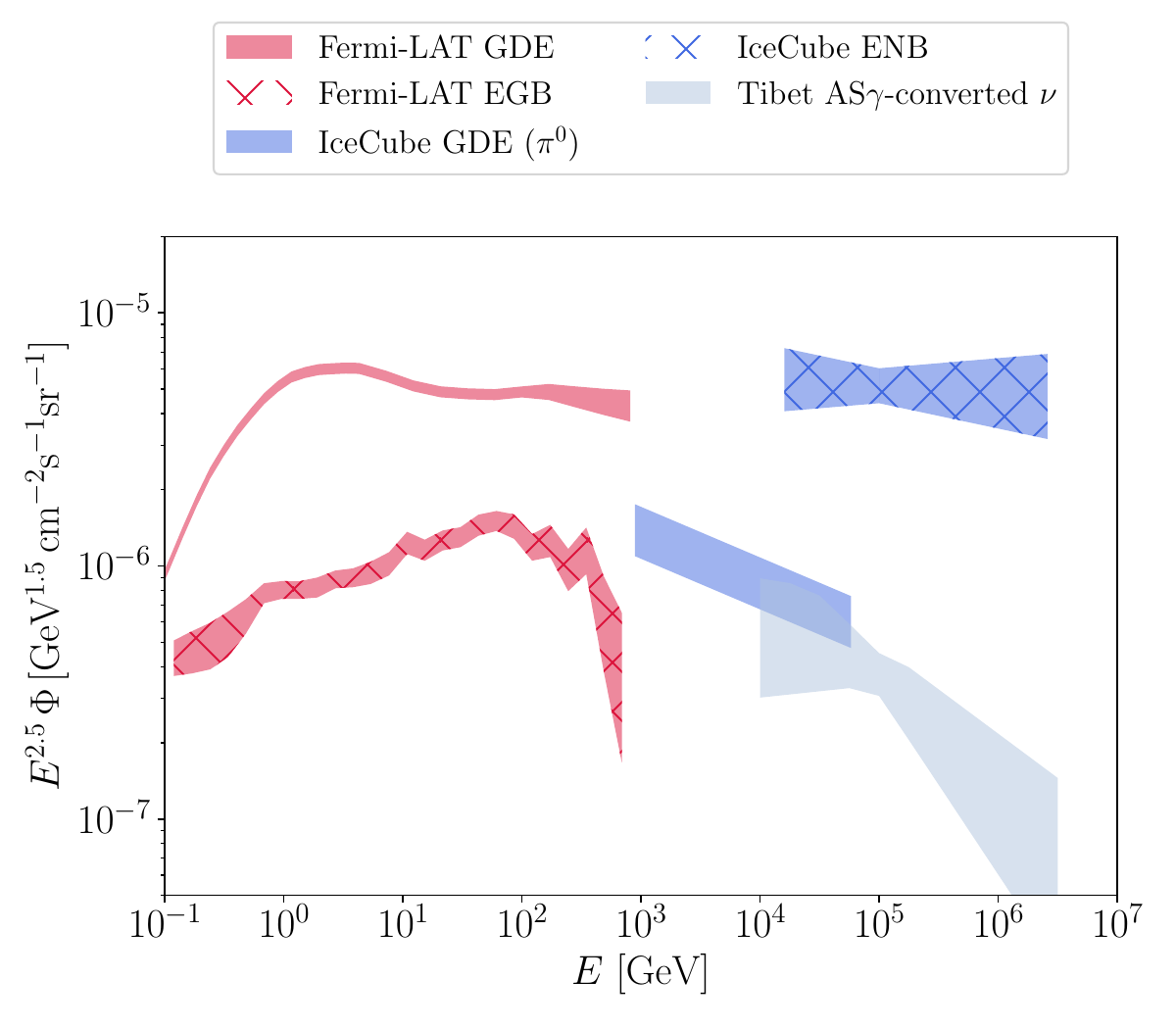}
\end{center}
\caption{\label{fig:extragal}  
Comparison of the all-sky-averaged Galactic (unhatched 
bands) and extragalactic (hatched bands) neutrino (blue) 
and gamma-ray (red) fluxes, with the widths of the bands 
representing the associated uncertainties. The Galactic 
components include the diffuse neutrino emission from 
the Galactic plane measured by IceCube using the 
$\pi^0$ template (\citealp{IceCubeGP};  blue band), the 
neutrino flux inferred from  the Galactic diffuse   emission (GDE) measured by Tibet AS$\gamma$ (
\citealp{Tibet21, Fang:2021ylv}; light blue band), 
and the diffuse gamma-ray emission described by the 
{\it Fermi}-LAT interstellar emission model 
(\citealp{4FGL}; red band). The extragalactic components 
include the extragalactic diffuse neutrino background (ENB)
measured by IceCube (\citealp{cascade6yr}; blue hatched band) 
and the extragalactic gamma-ray background (EGB) measured by 
{\it Fermi}-LAT (\citealp{FermiIGRB}; red hatched band).  The plot is adapted from \citet{Fang:2023azx}. 
}
\end{figure}

A striking feature of the 
neutrino sky is that the contribution from the Milky Way 
is subdominant to the collective emission from 
extragalactic sources. This contrasts sharply with the 
electromagnetic sky, in which the Milky Way is a dominant 
feature, as for example illustrated by the comparison  between the 
Galactic and extragalactic diffuse gamma-ray fluxes in Figure~\ref{fig:extragal}.

The ratio of the high-energy neutrino luminosity of an 
average external galaxy with a stellar mass comparable 
to that of the Milky Way to that of our own Galaxy can 
be estimated using the following relation:
\begin{equation} \label{comparison}
\rm \frac{L_\nu^{EG}}{L_\nu^{MW}} \sim 120\, \left(\frac{\Phi_\nu^{EG}/\Phi_\nu^{MW}}{5}\right)\left(\frac{n_0}{0.01\,Mpc^{-3}}\right)^{-1}\left(\frac{\xi}{3}\right)^{-1}\left(\frac{F_\epsilon}{1}\right)\,,
\end{equation}
where $n_0$ is  the local density of galaxies with a stellar mass similar to
that of the Milky Way and 
$\Phi_\nu^{\rm EG}$ is the extragalactic neutrino flux, 
which is related to the average neutrino luminosity of 
such galaxies, $L_\nu^{\rm EG}$, through 
$\Phi_\nu^{\rm EG} = n_0 c t_H L_\nu^{\rm EG}\,\xi$, 
where $t_H$ is the Hubble time and $\xi \sim 0.5-3$ 
accounts for the cosmic evolution of the source population. 
Similarly, the Galactic neutrino flux, $\Phi_\nu^{\rm MW}$, 
is related to the neutrino luminosity of the Milky Way, 
$L_\nu^{\rm MW}$, through 
$\Phi_\nu^{\rm MW} =  ({3}/{4\pi r_0^2})\,
L_\nu^{\rm MW}\,F_\epsilon$, 
where $r_0$ is the distance from the Sun to the Galactic 
center and $F_\epsilon$ is a geometric factor of order 
unity that accounts for the spatial distribution of 
neutrino emission within the Galaxy. More detailed calculations are presented in 
\citet{Fang:2023azx}.

 Even adopting a conservative 
estimate of the observed flux ratio, 
$\Phi_\nu^{\rm EG}/\Phi_\nu^{\rm MW} \simeq 5$, 
the inferred average neutrino luminosity of an external 
galaxy exceeds that of the Milky Way by approximately 
two orders of magnitude. We therefore conclude that the 
Milky Way, in its present state, is a relatively faint 
neutrino emitter compared to the source populations 
that dominate the astrophysical neutrino background. 
Given that active galaxies are among the first 
astrophysical neutrino sources identified by IceCube, 
it is tempting to speculate that the relatively quiescent 
state of the supermassive black hole at the center of 
our Galaxy over the past few million years may account for its low neutrino luminosity.


\section{Galactic plane neutrino emission}\label{sec:GP}


The neutrino emission from the Galactic plane (GP) is expected to consist of two components: diffuse emission arising from interactions between the Galactic cosmic-ray sea and interstellar gas, and emission from individual astrophysical sources. The total Galactic plane neutrino intensity can therefore be expressed as
\begin{equation}
    I_{\rm GP} = I_{\rm diffuse} + I_{\rm sources}.
\end{equation}

Both components, if produced through hadronic interactions, are expected to be accompanied by pionic gamma-ray emission. Although no individual Galactic neutrino sources have been firmly identified, gamma-ray observations have revealed a population of Galactic TeV–PeV emitters, providing a basis for investigating their potential contributions to the neutrino sky through a multi-messenger connection.

High-energy neutrinos and gamma rays are produced together through the decay of charged and neutral pions, respectively. Neutral pions decay into two gamma rays, $\pi^0\to\gamma+\gamma$, while charged pions produce three neutrinos and antineutrinos through decay chains such as $\pi^+\to\mu^++\nu_\mu$, followed by $\mu^+\to e^++\bar\nu_\mu+\nu_e$. The resulting relationship between the pionic gamma-ray flux and the all-flavor neutrino flux can be approximated as
\begin{equation}\label{eqn:E2dNdE_gamma_nu}
    E_\gamma^2 \frac{dN_{\gamma}}{dE_\gamma} \approx \frac{4}{K_\pi}\,\frac{1}{3} E_\nu^2 \frac{dN_\nu}{dE_\nu} \Big|_{E_\nu = E_\gamma/2},
\end{equation}
where $K_\pi$ denotes the ratio of charged to neutral pions produced, with $K_\pi\approx 2$ ($1$) for $pp$ ($p\gamma$) interactions. We refer readers to \cite{Fang:2024nxn} for a discussion of the applicability of this approximation to interactions involving nuclei and its comparison with numerical calculations.

In addition, cosmic-ray electrons and positrons, originating from sources such as pulsars and supernova remnants, produce gamma rays through inverse Compton scattering off the cosmic microwave background and interstellar radiation fields, as well as through bremsstrahlung interactions with interstellar gas.

This multi-messenger connection allows gamma-ray observations to inform the interpretation of the Galactic plane neutrino emission and, conversely, enables neutrino measurements to constrain the origin of Galactic gamma-ray emission. 

In the following, we first review the current understanding of diffuse and source-related gamma-ray emission based on observations and theoretical modeling. We then discuss how multi-messenger observations can disentangle the contributions of these two components and reveal the hadronic gamma-ray emitters. 

\subsection{Diffuse emission}

\subsubsection{Gamma-ray observations}\label{subsec:gamma}

Galactic diffuse gamma-ray emission (GDE) has been extensively studied across a broad energy range. At GeV energies, comparisons between {\it Fermi}-LAT observations and diffuse emission models generated using the GALPROP code  \citep{Strong:1998pw} indicate that pion decay dominates the Galactic diffuse emission at 1--30~GeV, while the inverse Compton component becomes comparable at 30--100~GeV \citep{1202.4039}.

At TeV energies, the GDE has been measured by ARGO-YBJ between 350~GeV and 2~TeV \citep{ARGO-YBJ:2015cpa} and by H.E.S.S., with the latter estimating a hadronic contribution of approximately 36\% to the gamma-ray emission in the analyzed region \citep{HESS:2014ree}. More recently, HAWC measured the GDE using a spatial template for the diffuse emission \citep{2310.09117}, while LHAASO-WCDA measured the emission between 1 and 25~TeV after masking known gamma-ray sources \citep{LHAASO:2024lnz}. The WCDA measurements show that the diffuse emission can be described by power-law spectra $dN/dE\propto E^\alpha$ with indices of $ \alpha= -2.67$ in the inner Galactic region ($15^\circ < l < 125^\circ$, $|b| < 5^\circ$) and $\alpha = -2.83$ in the outer region ($125^\circ < l < 235^\circ$, $|b| < 5^\circ$).

At higher energies, the Tibet AS$\gamma$ observatory detected diffuse gamma-ray emission between 100~TeV and 1~PeV \citep{Tibet21}. The highest-energy events, above 398~TeV, were observed away from known TeV gamma-ray sources \citep{Kato:2024kxn, Kato:2024ybi}, although several events were located within $4^\circ$ of the Cygnus Cocoon. Diffuse emission at these energies was subsequently confirmed by LHAASO-KM2A, which measured spectra consistent with a power-law spectrum with index $ \alpha = -2.99$ in both the inner and outer Galactic regions. The spatial distribution of the emission broadly follows that of the interstellar gas, supporting a hadronic origin. The diffuse gamma-ray flux measured by LHAASO is approximately a factor of three lower than that reported by Tibet AS$\gamma$. 

\begin{figure}[t]
\begin{center}
\includegraphics[width=0.9\linewidth]{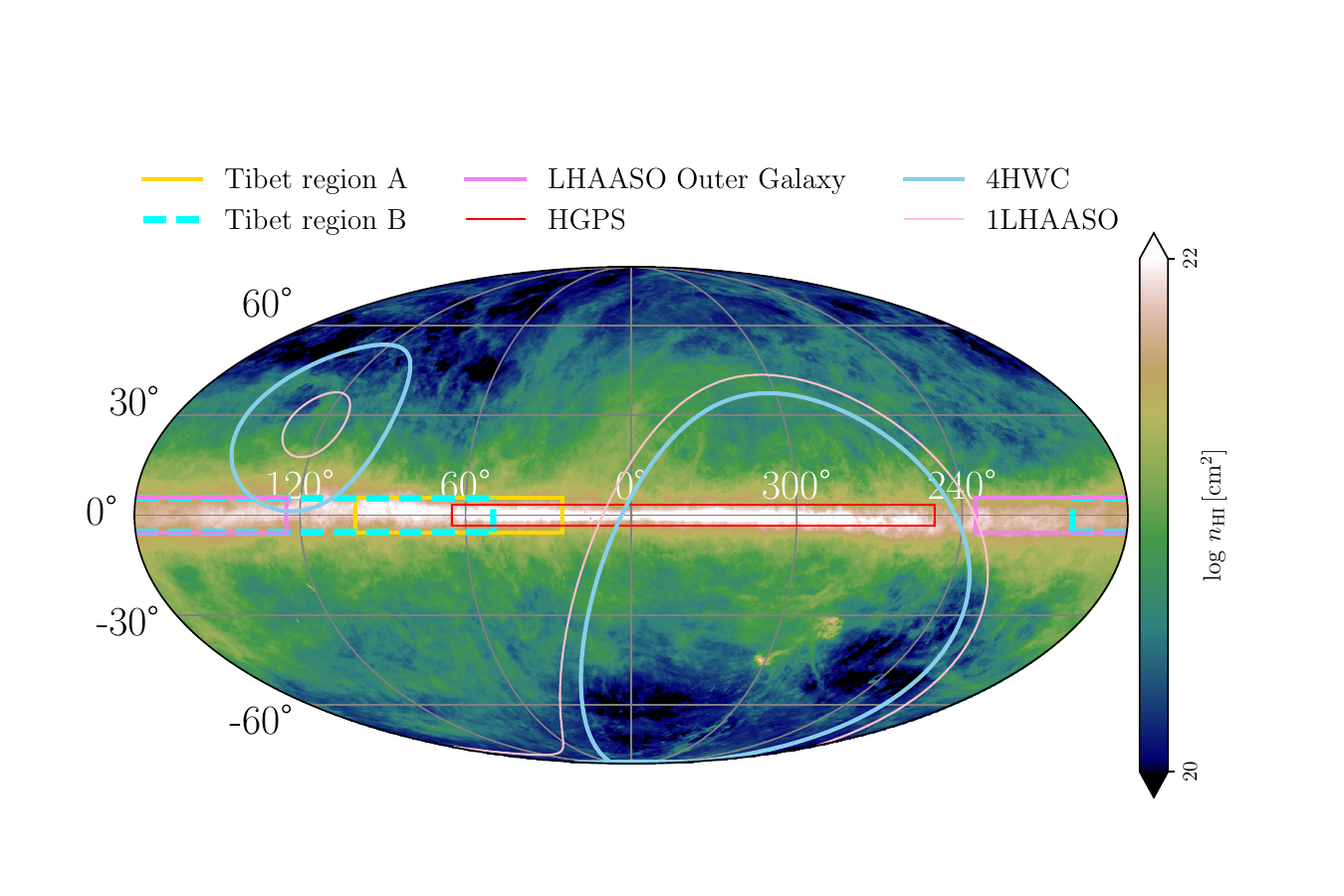}
\end{center}
\caption{\label{fig:skymap}
Sky coverage of gamma-ray observations in Galactic coordinates. Regions surveyed for gamma-ray sources include the H.E.S.S. Galactic Plane Survey (HGPS; red rectangle; \citealp{HESS:2018pbp}), the Fourth HAWC Catalog (4HWC; sky-blue curves; \citealp{4hwc}), and the First LHAASO Catalog (1LHAASO; light pink curves; \citealp{1LHAASO}). Regions used for Galactic diffuse gamma-ray emission measurements include regions A (yellow rectangle) and B (cyan dashed rectangle) of the Tibet AS$\gamma$ Observatory \citep{Tibet21}, and the outer Galaxy region observed by LHAASO (purple rectangle; \citealp{2305.05372}). LHAASO also measured the GDE in the inner Galaxy ($15^\circ < l < 125^\circ$, $|b| < 5^\circ$), which is omitted from the figure to avoid overlapping annotations. Both {\it Fermi}-LAT and IceCube provide full-sky coverage. The background shows the neutral hydrogen (H\,I) 21-cm emission from the HI4PI survey \citep{2016A&A...594A.116H}, with the column density indicated by the color bar. The plot is adapted from \citet{2023ApJ...957L...6F}.
}
\end{figure}

The sky regions covered by various diffuse   emission measurements are summarized in Figure~\ref{fig:skymap}.

\subsubsection{Models}\label{subsec:diffModels}

After escaping from Galactic particle accelerators, cosmic rays diffuse through the turbulent Galactic magnetic field. Their confinement time in the Galaxy is governed by the rigidity-dependent diffusion coefficient. During their propagation, cosmic rays interact with interstellar gas, producing charged and neutral pions whose subsequent decays yield neutrinos and gamma rays. The resulting emission from the Galactic cosmic-ray sea is referred to as  {\it Galactic interstellar gamma-ray emission}.

In practice, unresolved astrophysical sources may also contribute to the observed diffuse-like emission. Consequently, the term {\it Galactic diffuse emission} is often used to describe the combined contributions from the truly diffuse cosmic-ray sea and unresolved sources. 

Several models of the Galactic cosmic-ray propagation have been developed to predict diffuse gamma-ray and neutrino emission. In particular, the following models were developed to explain recent gamma-ray measurements and have been adopted in Galactic neutrino analyses:

\begin{itemize}

\item {\bf Fermi-$\pi^0$ model.} This model is based on GALPROP, assuming spatially uniform cosmic-ray diffusion, and is normalized to the 0.1--100~GeV {\it Fermi}-LAT observations. For applications to high-energy neutrino analyses, the model is typically extrapolated to higher energies assuming a power-law spectrum proportional to $E^{-2.7}$.

\item {\bf KRA models.} The KRA$\gamma$-optimized model \citep{Gaggero:2015xza} extends conventional cosmic-ray propagation models by introducing a spatially dependent diffusion coefficient, whose rigidity dependence, characterized by the spectral index $\delta$, varies with Galactocentric radius. This leads to a harder cosmic-ray spectrum and enhanced gamma-ray and neutrino emission toward the Galactic center. Variants of this model, incorporating different assumptions about the cosmic-ray spectrum, have been shown to reproduce the Tibet AS$\gamma$ \citep{DelaTorreLuque:2022ats} and LHAASO measurements \citep{Luque:2022buq}.

\item {\bf CRINGE model.} The CRINGE model \citep{Schwefer:2022zly} assumes a spatially uniform but rigidity-dependent diffusion coefficient and adopts a cosmic-ray spectrum constrained by measurements from AMS-02, DAMPE, IceTop, and KASCADE. This approach provides a data-driven description of the cosmic-ray population and its associated diffuse gamma-ray and neutrino emission.

\end{itemize}

A central question in modeling the GDE is whether conventional cosmic-ray propagation models can account for the observed emission at multi-TeV to PeV energies. Models assuming spatially uniform diffusion properties and a cosmic-ray spectrum fixed to local measurements can broadly reproduce gamma-ray observations up to $\sim1$~TeV, but tend to underpredict the measured diffuse flux above 10~TeV by a factor of 2--3 \citep{ 2305.05372, Schwefer:2022zly,LHAASO:2024lnz}.

Several explanations have been proposed for this discrepancy. One possibility is that unresolved gamma-ray sources contribute significantly to the measured diffuse emission, allowing conventional propagation models to remain compatible with the TeV-PeV gamma-ray observations \citep{ 2107.14584, Yan:2023hpt, Roberts:2026cjf}. Alternatively, the cosmic-ray sea itself may be more intense or spectrally harder in certain regions of the Galaxy than inferred from local measurements. Such enhancements can arise from spatial variations in cosmic-ray diffusion \citep{Luque:2022buq} or from nonuniform cosmic-ray injection by Galactic accelerators \citep{Fang:2023azx, Roy:2024ouv}. The latter is particularly plausible at energies near and above the cosmic-ray knee, because the shorter Galactic residence times of higher-energy cosmic rays and the rarity of accelerators capable of reaching these energies can lead to substantial local fluctuations in the cosmic-ray density \citep{Evoli:2021ugn, Fang:2026ydz}.

These scenarios have different implications for the origin and spatial distribution of Galactic neutrino emission, making neutrino observations a valuable independent probe of the cosmic-ray population and the contribution of unresolved sources.

\subsection{TeV-PeV gamma-ray sources}

To date, more than 350 sources have been recorded in the online TeV gamma-ray source catalog TeVCat. A substantial fraction of these sources were identified through gamma-ray sky surveys. The H.E.S.S. Galactic Plane Survey (HGPS) \citep{HESS:2018pbp} cataloged 78 sources in the inner Galaxy, covering Galactic longitudes $250^\circ < l < 360^\circ$ and $0^\circ < l < 65^\circ$, and latitudes $|b|\leq 3^\circ$. The first LHAASO catalog (1LHAASO) \citep{1LHAASO} contains 90 sources, including 43 detected at ultrahigh energies (UHE; $\geq 100$ TeV), covering declinations from $-20^\circ$ to $80^\circ$. The fourth HAWC catalog (4HWC) \citep{4hwc} reports 85 sources, of which 22 have no counterparts in 1LHAASO, within a declination range of $-26^\circ$ to $64^\circ$. The sky regions covered by the source surveys are also illustrated in Figure~\ref{fig:skymap}.

These gamma-ray catalogs provide the basis for constructing source models and spatial templates for Galactic neutrino emission. \citet{Abe_2024} developed an all-sky gamma-ray source template for simulations of the Cherenkov Telescope Array Observatory (CTAO) and the Southern Wide-field Gamma-ray Observatory (SWGO) \citep{SWGO:2025taj}. More recently, \citet{Seen:2026dbk} combined sources from the {\it Fermi}-LAT 14-year source catalog (4FGL-DR4) \citep{4fgl_dr4}, HGPS, 1LHAASO, and 4HWC to construct ReGal-$\gamma$, a GeV-PeV neutrino source model based on resolved Galactic gamma-ray sources. Extragalactic sources and sources associated with pulsars, including pulsars, pulsar wind nebulae (PWNe), and TeV halos, were excluded to focus on potential hadronic neutrino emitters.  

Because gamma-ray observations are flux-limited, a potentially substantial population of Galactic sources remains unresolved. The contribution of these sources can be estimated by extrapolating the luminosity functions and spatial distributions inferred from resolved source populations. \citet{Abe_2024} developed a synthetic gamma-ray source population consisting of three major classes: supernova remnants (SNRs), PWNe, and gamma-ray binaries, based on their birth rates and Galactic spatial distributions. In contrast, the models of \citet{2107.14584} and \citet{Schwefer:2022zly} primarily consider synthetic pulsar populations, with gamma-ray luminosities and spectra extrapolated from TeV observations.


\begin{figure}[h]
\begin{center}
\includegraphics[width=0.5\linewidth]{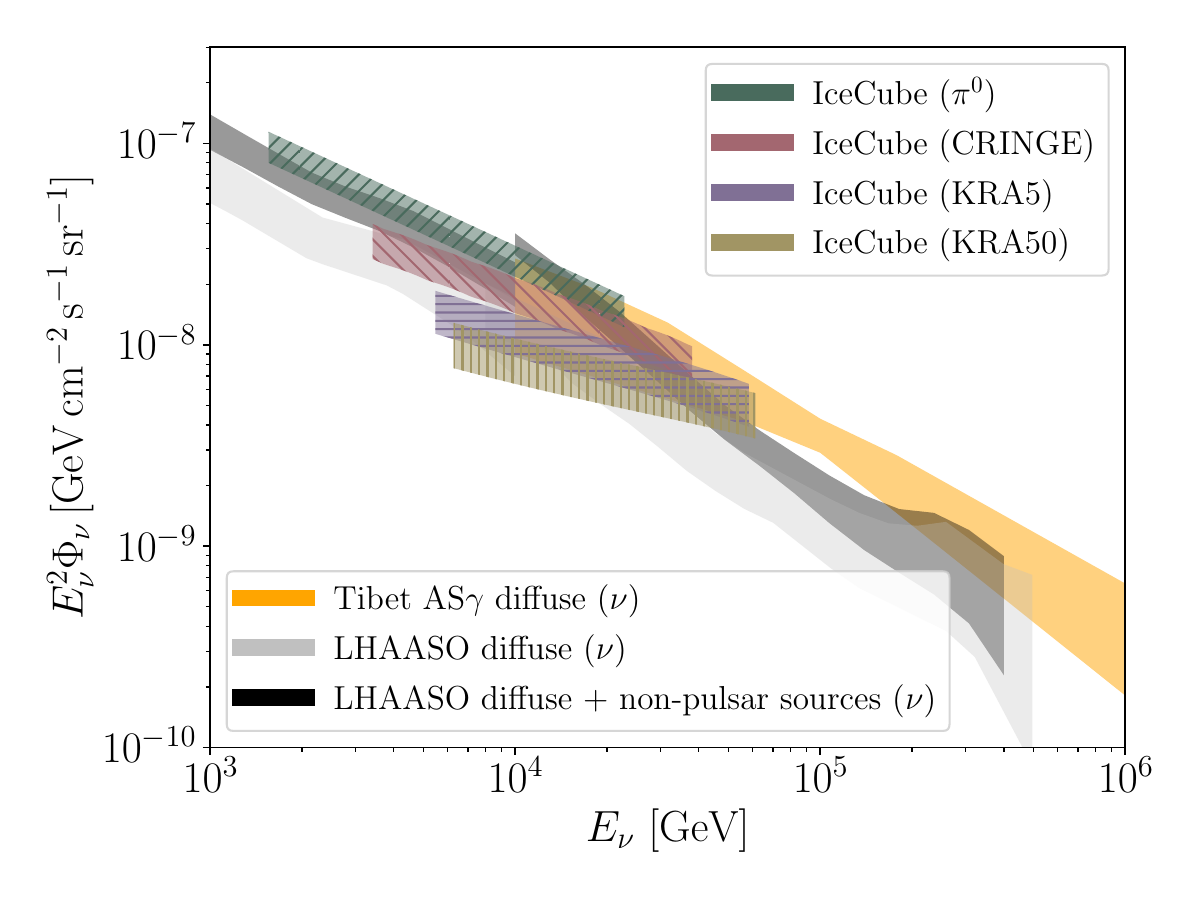}
\includegraphics[width=0.47\linewidth]{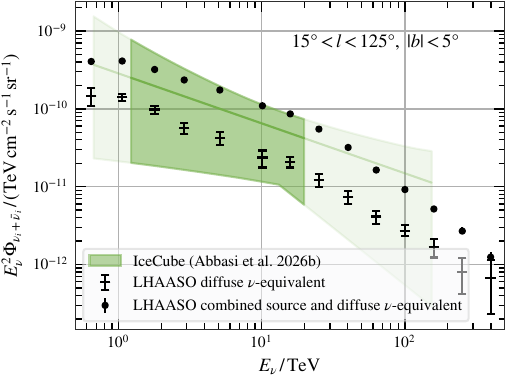}
\end{center}
\caption{\label{fig:GDE_SED} {\bf Left:} All-flavor, $4\pi$-averaged neutrino intensity from the Galactic plane measured by IceCube using four spatial templates: Fermi $\pi^0$ (green hatched), CRINGE (pink hatched), KRA$_\gamma^5$ (purple hatched), and KRA$_\gamma^{50}$ (yellow hatched). The measurements are compared with the full-sky neutrino intensities inferred from the diffuse gamma-ray emission observed by Tibet AS$\gamma$ (orange) and LHAASO (light grey), as well as the combined contribution from LHAASO diffuse emission and sources not powered by pulsars (dark grey). {\bf Right: } (from \citet{IceCube:2026hqk}) Per-flavor neutrino flux measured using IceCube cascade data from the inner Galaxy region defined by LHAASO. The green line represents the best-fit power-law model, with the shaded green band indicating its uncertainty. The dark and light green regions correspond to the 68\% and 95\% sensitive energy ranges, respectively. For comparison, the plus and dot markers show the LHAASO diffuse and combined diffuse and source fluxes, respectively, converted to per-flavor neutrino fluxes.
}
\end{figure}

\subsection{Multi-messenger implications}

Figure~\ref{fig:GDE_SED} compares the neutrino fluxes measured using various Galactic emission templates (left) and within a specific region of the sky (right) with those inferred from gamma-ray observations. In both the full-sky and partial-sky comparisons, the observed Galactic neutrino flux is broadly consistent with the diffuse gamma-ray flux measured by {\it Fermi}-LAT at $\sim 1$ TeV and by Tibet AS$\gamma$ above $\sim 100$ TeV, after accounting for the relation between neutrino and gamma-ray energies and fluxes (equation~\ref{eqn:E2dNdE_gamma_nu}), a geometric correction to convert the partial-sky gamma-ray measurements to full-sky-equivalent fluxes, and gamma-ray attenuation at the highest energies \citep{Fang:2021ylv,Fang:2023azx}. This correspondence suggests that, to first order, the observed neutrino and gamma-ray emission may share a common hadronic origin, primarily through interactions of cosmic-ray protons and heavier nuclei with interstellar gas.

By combining observations of resolved gamma-ray sources with LHAASO measurements of the Galactic diffuse gamma-ray emission, Figure~\ref{fig:GDE_SED} further suggests that the Galactic neutrino flux observed by IceCube may be dominated by the Galactic diffuse emission. Both of its components, namely truly diffuse emission by the Galactic cosmic-ray sea and contributions from unresolved hadronic sources, may contribute substantially to the observed neutrino flux, particularly at high energies \citep{2023ApJ...957L...6F,2023ApJ...956L..44V,Kaci:2024lwx,2024PhRvD.109d3007A,2024ApJ...969..161G}.

\begin{figure}[h]
\begin{center}
\includegraphics[width=0.475\linewidth]{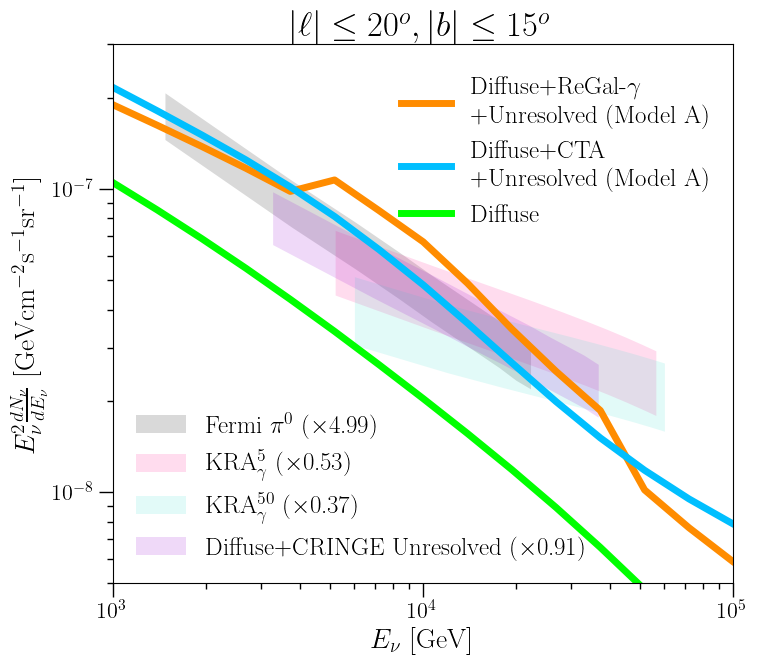}
\includegraphics[width=0.475\linewidth]{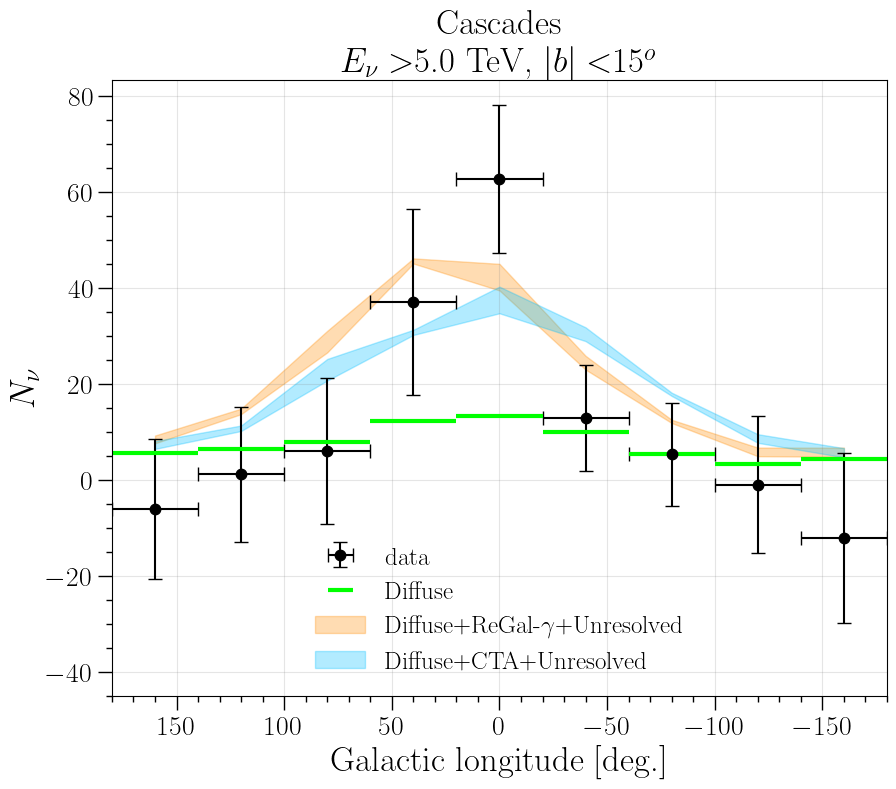}
\end{center}
\caption{\label{fig:lplot_model}  (from \citealp{Seen:2026dbk}) Per-flavor neutrino flux in the inner Galaxy (left) and longitudinal distribution of IceCube cascade event counts (right), compared with model predictions. The colored bands in the left panel show the neutrino fluxes reported by IceCube using different spatial templates, as described in Section~\ref{subsec:diffModels}, scaled from the all-sky best-fit fluxes by the corresponding renormalization factors listed in the legend. The data points in the right panel are identical to those shown in the left panel of Figure~\ref{fig:nu_SED}. The green lines show the predictions of the CRINGE diffuse emission model, while the solid orange and blue lines show two models that include additional contributions from resolved and unresolved sources. The shaded regions surrounding the orange and blue lines in the right panel represent uncertainties in the unresolved source models.
}
\end{figure} 

Nevertheless, the relative contributions of truly diffuse emission and sources can vary significantly across the Galactic plane. In particular,  emission from resolved and unresolved sources may dominate over that produced by the Galactic cosmic-ray sea toward the inner Galaxy. Based on the longitudinal distributions of diffuse gamma-ray emission and resolved sources, \citet{Seen:2026dbk} demonstrated that the source contribution may be particularly significant in the inner Galaxy and that the combined flux from truly diffuse emission, resolved sources, and unresolved sources may account for the neutrino flux observed by IceCube without requiring any renormalization, as shown in the left panel of Figure~\ref{fig:lplot_model}. Moreover, the spatial distribution of these sources naturally leads to a concentration of neutrino emission toward the Galactic center, as illustrated in the right panel of Figure~\ref{fig:lplot_model}. This enhanced contribution from sources may help explain the inner-Galaxy excess reported by \citet{IceCube:2026plr}.

\subsection{Open questions}

Although the observation of neutrino emission from the Galactic plane remains at the discovery level, several intriguing implications have already emerged. Notably, conventional diffuse emission models already underpredict the LHAASO GDE flux by 2-3 times. If a significant fraction of unresolved gamma-ray sources are leptonic emitters, as suggested by models such as those proposed in \citet{  2107.14584, Dekker:2023six, Yan:2023hpt}, their contributions could bridge the gap between the gamma-ray observations and conventional diffuse emission predictions. However, these sources would still not  produce sufficient neutrino emission to account for the IceCube measurement, leaving the gamma-ray and neutrino observations difficult to reconcile.

To account for the neutrino flux measured by IceCube, the Galactic diffuse gamma-ray emission above $\sim 10$~TeV needs to be predominantly of hadronic origin. In addition, a substantial fraction of the gamma-ray emission from resolved Galactic sources would need to arise from hadronic processes, as illustrated in Figure~\ref{fig:GDE_SED} by the comparison between the combined source and diffuse gamma-ray flux and the measured Galactic plane neutrino flux. This is particularly intriguing, and somewhat unexpected, from the perspective of gamma-ray astronomy. Many UHE gamma-ray sources exhibit hard spectra extending to tens of TeV, with spectral shapes that can be well explained by inverse Compton scattering of relativistic electrons. If a substantial fraction of these sources are instead hadronic emitters, they could pose a challenge to 
 standard diffusive shock acceleration models, which typically predict particle injection spectra of $dN/dE \propto E^{-2}$ or softer. Explaining significantly harder spectra may require invoking alternative acceleration mechanisms, such as magnetic reconnection, or accounting for effects that can harden the particle spectrum, such as nonlinear shock modification and particle escape.


One possibility is that some Galactic neutrino sources are opaque to gamma rays, analogous to extragalactic neutrino sources such as NGC~1068. Despite the enormous difference in their physical sizes, the coronae of supermassive and stellar-mass black holes can have comparable compactness parameters, as well as similar relative timescales for particle acceleration and radiative processes relevant to neutrino production \citep{Fang:2024wmf}. Consequently, the coronae of stellar-mass black holes in the Milky Way could contribute to the observed Galactic neutrino flux, while their accompanying gamma-ray emission may be substantially attenuated within or in the vicinity of the sources. See Section~\ref{subsec:XRBs} for a more detailed discussion of this source class, including its energetics.

At present, however, the measured Galactic neutrino flux remains subject to substantial uncertainties. A more precise measurement of the  spectrum of Galactic neutrinos, particularly above $\sim 50$~TeV, will be essential for establishing the consistency between gamma-ray and neutrino observations and distinguishing among the scenarios discussed above. Equally important will be improved measurements of the spatial distribution of neutrino emission along the Galactic plane. Such observations will help disentangle the relative contributions of discrete sources and truly diffuse emission, as well as identify individual neutrino sources within the Galaxy.

\section{individual Galactic neutrino sources}

The search for neutrino emission from individual Galactic cosmic-ray sources has so far yielded no significant detections. Extensive searches have been conducted using stacked gamma-ray source catalogs \citep{IceCube:2019cia,IceCube:2020svz,IceCube:2022heu,IceCube:2023ujd}, catalogs of supernova remnants (SNRs), pulsar wind nebulae (PWNe), and unidentified gamma-ray sources \citep{IceCube:2019lzm,IceCube:2019cia,IceCubeGP}, as well as targeted searches for individual sources such as MGRO~J1908$+$06 \citep{Halzen:2016seh,IceCube:2018ndw,IceCube:2019cia} and the Cygnus Cocoon \citep{Thiesmeyer:2025qgo}.

\subsection{Steady and Long-Lived Emitters}

\subsubsection{Star-forming regions and the Cygnus Cocoon}

Stellar clusters, consisting of massive young stars, are plausible sites of proton acceleration to very high energies (VHEs), through either stellar-wind interactions or shocks driven by supernova remnants expanding within wind-blown bubbles \citep{Ackermann:2011lfa,Aharonian:2018oau,Cristofari:2021jkl}. Several stellar clusters and star-forming regions have been detected in gamma rays above 100~TeV and are considered candidate hadronic PeVatrons.

\begin{itemize}

\item \textbf{Galactic center region.}
Gamma-ray emission originating near Sgr~A* \citep{HESS:2016pst,HESS:2017tce,Adams:2021kwm,MAGIC:2020kxa}, together with the detection of sources extending beyond 100~TeV in the surrounding region \citep{HESS:2026xpv}, suggests that PeV cosmic rays may be accelerated and subsequently interact with dense gas in the central molecular zone. A search for neutrino emission from this region, using a gamma-ray emission model derived from HAWC observations, yielded an upper limit that does not yet constrain the expected neutrino signal, highlighting the need for greater neutrino exposure \citep{Yun-Carcamo:2026pnn}.

\item \textbf{Cygnus Cocoon.}
The Cygnus Cocoon is an extended gamma-ray emitting region with a radius exceeding $2^\circ$, surrounding the Cygnus~X star-forming complex. It has been observed by {\it Fermi}-LAT at 1--100~GeV \citep{Ackermann:2011lfa,Astiasarain:2023zal}, HAWC \citep{Abeysekara:2021yum}, and LHAASO \citep{LHAASO:2023uhj}. Its gamma-ray spectrum steepens from approximately $dN/dE\propto E^{-2.2}$ at 1--100~GeV to $E^{-2.64}$ at 1--100~TeV, potentially indicating a maximum acceleration energy or the escape of the highest-energy particles \citep{Abeysekara:2021yum}. The detection of photons at extreme energies, together with the absence of detectable diffuse X-ray emission from the Cocoon \citep{Mizuno:2015jua,Guevel:2022esw}, supports a hadronic interpretation.
In the broader vicinity of the Cocoon, LHAASO has identified an extended gamma-ray emitting structure in the Cygnus X star-forming region, known as the Cygnus Bubble, which extends to an angular radius of approximately $10^\circ$. Photons with energies reaching 2.5~PeV have been reported from this region \citep{Tibet21,LHAASO:2023uhj}, suggesting the presence of an exceptionally powerful Galactic cosmic-ray accelerator, or ``super-PeVatron.'' Searches for associated high-energy neutrino emission have been performed \citep{Kheirandish:2019bke,Thiesmeyer:2025qgo}.

\item \textbf{Other star-forming regions.}
In the Southern sky, the massive stellar clusters Westerlund~1 and Westerlund~2 have also been detected at TeV energies \citep{hess2012,hess2018,Tibaldo:2026fzd}. Additional candidate gamma-ray emitting stellar clusters have been identified through multiwavelength studies \citep{Mitchell:2024yuy} and gamma-ray observations \citep{LHAASO:2026mzd}.

\end{itemize}

\subsubsection{Supernova remnants}

SNRs constitute an important population of GeV gamma-ray emitters, with several exhibiting the characteristic pion-decay feature that provides direct evidence of hadronic cosmic-ray interactions. However, most known SNRs are either undetected at VHEs (0.1--100~TeV) or exhibit steep gamma-ray spectra in this energy range. This presents a challenge to the hypothesis that SNRs are responsible for accelerating the bulk of Galactic cosmic rays up to the knee \citep{Aharonian:2018oau,Cristofari:2021jkl}. Nevertheless, several SNRs have been found to exhibit gamma-ray emission extending into the ultrahigh-energy (UHE) regime.

\begin{itemize}

\item \textbf{SNR G106.3+2.7.}
Located at a distance of approximately 800~pc, G106.3+2.7 is one of the nearest middle-aged SNRs and has been observed by nearly every major gamma-ray observatory \citep{HAWC:2020nvc,TibetASg:2021kgt,2021Natur.594...33C,Acciari:2009zz,MAGIC:2022iap}. The highest-energy gamma-ray emission is spatially coincident with a nearby molecular cloud \citep{TibetASg:2021kgt}. Furthermore, the absence of a corresponding 1--10~GeV gamma-ray component places strong constraints on leptonic scenarios, as electrons capable of upscattering photons of the interstellar radiation field to hundreds of TeV are also expected to produce GeV gamma rays through bremsstrahlung and inverse Compton scattering, lending support to a hadronic PeVatron interpretation \citep{Fang:2022uge}.

\item \textbf{W51C.}
Gamma-ray emission from W51C has been detected up to approximately 200~TeV \citep{MAGIC:2012anb,LHAASO:2024fym}. However, its spectrum is relatively soft, with a spectral index steeper than 3 above 10~TeV. 

\item \textbf{IC~443.}
IC~443 is a gamma-ray emitting SNR observed by {\it Fermi}-LAT, MAGIC \citep{MAGIC:2007ymg}, VERITAS \citep{VERITAS:2009mvr}, HAWC \citep{HAWC:2025vuk}, and LHAASO \citep{LHAASO:2025aoo}. Its gamma-ray emission is spatially associated with molecular material, and the characteristic $\pi^0$-decay bump at sub-GeV energies provides evidence for hadronic interactions \citep{Fermi-LAT:2013iui}. The VHE spectrum is approximately described by a power law with an index of $\sim3.0$, extending beyond $\sim30$~TeV without an apparent cutoff. An additional extended gamma-ray source in its vicinity may also be physically associated with the remnant \citep{LHAASO:2025aoo}.

\item \textbf{RX~J1713.7$-$3946.}
This young SNR in the Southern sky is among the brightest TeV gamma-ray remnants and has been detected up to tens of TeV by H.E.S.S. \citep{Abdo:2011pb,HESS:2017jnk}. Similar to G106.3+2.7, it exhibits a hard spectrum in the GeV band. Its high gamma-ray surface brightness makes it an important target for investigating cosmic-ray acceleration in young SNRs.

\item \textbf{Other SNRs.}
Several other well-studied remnants, including RX~J0852.0$-$4622 (Vela Jr.) \citep{HESS:2016wtt}, Cassiopeia~A \citep{MAGIC:2017hoy,LHAASO:2025xmn}, and Tycho \citep{Giordano:2011ty,VERITAS:2017qhy}, exhibit spectral cutoffs in the TeV gamma-ray band. Although these remnants may accelerate hadronic cosmic rays, their observed gamma-ray spectra suggest that their contribution to the Galactic cosmic-ray population around the knee is limited.

\end{itemize}

\subsubsection{Compact Object Binaries}\label{subsec:XRBs}

Recent gamma-ray observations have revealed a growing population of compact object binaries that emit photons at energies beyond 100~TeV. Based on the morphology and temporal properties of their gamma-ray emission, these sources can be broadly divided into two groups. The first group, including SS~433 \citep{HAWC:2018gwz, HAWC:2024ysp, HESS:2024rlh}, V4641~Sgr \citep{Alfaro:2024cjd}, Cygnus~X-1, MAXI~J1820+070, and GRS~1915+105 \citep{LHAASO:2024psv}, exhibits steady gamma-ray emission spatially offset from the central compact objects. In the first two systems, the gamma-ray emission is spatially aligned with the jets launched by the stellar-mass black holes. The second group comprises sources whose gamma-ray emission is spatially coincident with the binary systems and modulated by their orbital motion. This group currently includes Cygnus~X-3 \citep{LHAASO:2025ysm} and LS~5039 \citep{HAWC:2025vfk}. The observed orbital modulation suggests that the gamma-ray emission originates within or in the immediate vicinity of the binary systems. Remarkably, the gamma-ray spectrum of Cygnus~X-3 extends up to 3.7~PeV, strongly favoring a hadronic origin given the severe synchrotron losses that limit the maximum energy attainable by electrons in such a compact environment.

Microquasars have long been proposed as sources of high-energy neutrinos, with several production mechanisms suggested in the literature. Protons accelerated by mildly relativistic internal shocks in the jet may interact with external X-ray photons or synchrotron photons produced by thermal electrons within the jet \citep{Levinson:2001as, Distefano:2002qw, Fang:2020tcd}. Hadronic interactions may also occur between accelerated protons and the dense equatorial wind or the wind of the companion star \citep{Christiansen:2005gw, Reynoso:2008nk, Kachelriess:2025hkj, Kuze:2025wda, Wei:2025zkm}. Other proposed mechanisms involve particle acceleration and subsequent hadronic interactions in the accretion corona \citep{Fang:2024wmf, Pasquevich:2026szw, Kawanaka:2026xbd}, or in transient relativistic plasma ejecta launched during transitions from hard to soft accretion states \citep{Bacon:2026jvz}.

The Galactic population of microquasars may collectively contribute substantially to the observed Galactic cosmic-ray and neutrino fluxes \citep{Cooper:2020tzq, Kantzas:2023oww, Fang:2024wmf, Zhang:2026eju}. However, the relatively low ambient gas densities in the gamma-ray emission regions of some of the observed microquasars disfavor efficient hadronuclear interactions, suggesting that their gamma-ray emission may instead be dominated by leptonic processes \citep{HAWC:2018gwz, HAWC:2024ysp, HESS:2024rlh, Kleimenov:2025bui, Vecchiotti:2026okk}.

\input{section4_galactic_sources_grouped}

\subsection{Transient Sources}

Transient Galactic phenomena, including novae, supernovae, and magnetar flares, provide additional opportunities to search for high-energy neutrino emission associated with particle acceleration in rapidly evolving environments.

\subsubsection{Novae}

The recurrent nova RS~Ophiuchi (RS~Oph), which hosts a white dwarf accreting material from a red giant companion, has been observed in gamma rays by {\it Fermi}-LAT, MAGIC, and H.E.S.S. \citep{MAGIC:2022rmr,HESS:2022qap}. The spectral and temporal properties of its GeV and VHE gamma-ray emission favor a hadronic origin over purely leptonic scenarios. In the classical nova V906~Carinae, the detection of temporally correlated optical and gamma-ray emission demonstrated the importance of radiative shocks in powering particle acceleration \citep{Aydi:2020znu}.

These observations suggest that novae, along with other transients powered by nonrelativistic shocks, are promising candidate sources of high-energy neutrinos \citep{Fang:2020bkm,2021NatAs...5..472W,2023PhRvD.108h3035G}. T~Coronae~Borealis is a particularly interesting recurrent nova candidate for future multi-messenger observations. Its substantially smaller distance, at $\sim 0.9$~kpc \citep{2025ApJ...983...76H},  compared with RS~Oph from which TeV gamma rays have been detected, makes it a potentially favorable target for neutrino searches. However, its neutrino detectability depends sensitively on the maximum proton energy achieved during the outburst \citep{Sarmah:2025vxa,Aydi:2026gse}.

\subsubsection{Supernovae}

High-energy neutrino emission is expected from hadronic cosmic-ray interactions in supernova shocks propagating through dense, confined circumstellar material, particularly in Type~II-P and Type~IIn events \citep{Murase:2017pfe,Fang:2020bkm,Murase:2023chr}. In addition to searches for high-energy neutrinos, detectors such as IceCube are sensitive to MeV neutrinos from nearby core-collapse supernovae \citep{IceCube:2011cwc}. Although individual MeV neutrino interactions generally cannot be reconstructed, a supernova burst can be detected statistically through a collective increase in the photomultiplier count rates, allowing the time evolution of the neutrino luminosity to be measured.

\subsubsection{Other transients}

Although large-volume Cherenkov neutrino detectors in ice and water are primarily optimized for TeV--PeV neutrinos, they can also probe transient neutrino emission in the 1--100~GeV energy range \citep{IceCube:2023rhf}. \citet{Partenheimer:2024qxw} explored the detectability of such emission across a range of astrophysical transients, including fast radio bursts, gamma-ray bursts, novae, and supernovae.

\section{Summary}

The detection of high-energy neutrino emission from the Galactic plane has established the Milky Way as a source of astrophysical neutrinos. However, its neutrino luminosity is substantially lower than the average inferred for extragalactic systems of comparable stellar mass, suggesting that the source populations dominating the diffuse extragalactic TeV neutrino flux are either absent or less active in our Galaxy today.

Gamma-ray observations by Tibet AS$\gamma$, HAWC, and LHAASO have revealed bright diffuse Galactic emission extending to PeV, alongside a diverse population of very-high-energy and ultra-high-energy gamma-ray sources. The flux and longitudinal distribution of the Galactic neutrino emission observed by IceCube are broadly consistent with expectations from hadronic interactions traced by the diffuse gamma-ray emission, potentially supplemented by contributions from individual hadronic accelerators, particularly in the inner Galaxy. 

Continued observations by IceCube, KM3NeT, and Baikal-GVD will improve the statistical precision and spatial characterization of Galactic neutrino emission, helping disentangle diffuse emission from discrete source contributions. Ultimately, next-generation neutrino telescopes with greater exposure and improved angular resolution, such as IceCube-Gen2 \citep{IceCube-Gen2:2020qha}, P-ONE \citep{P-ONE:2020ljt}, TRIDENT \citep{TRIDENT:2022hql}, HUNT \citep{2026NIMPA108671374C}, will be essential for progressing from the detection of collective Galactic emission to the identification and characterization of individual neutrino sources.

\section*{Funding}
K.F. acknowledges support from the National Science Foundation (PHY-2238916) and the Sloan Research Fellowship. This work was supported by a grant from the Simons Foundation (00001470, KF).



\bibliographystyle{Frontiers-Harvard} 

\providecommand{\prd}{Phys.\ Rev.\ D}
\providecommand{\nat}{Nature}
\providecommand{\apj}{Astrophys.\ J.}
\providecommand{\prl}{Phys.\ Rev.\ Lett.}
\providecommand{\apjl}{Astrophys.\ J.\ Lett.}
\bibliography{frontiers}




\end{document}

%% file: section4_galactic_sources_grouped.tex
\begin{table*}[t]
\centering
\caption{Galactic neutrino-source candidates discussed in Section~4, grouped into steady or long-lived sources and transients. The energies in parentheses indicate the approximate highest photon energies reported or the upper end of the measured gamma-ray spectra. A dash indicates that no such measurement is available or specified. Long-lived sources may exhibit periodic or state-dependent emission.}
\label{tab:galactic_neutrino_sources}
\small
\setlength{\tabcolsep}{5pt}
\renewcommand{\arraystretch}{1.15}
\begin{tabularx}{\textwidth}{@{}
>{\raggedright\arraybackslash}p{0.22\textwidth}
>{\raggedright\arraybackslash}X
>{\raggedright\arraybackslash}p{0.29\textwidth}@{}}
\toprule
Source class / region & Representative sources (reported maximum $E_\gamma$) & References \\
\midrule
\multicolumn{3}{@{}l}{\textbf{Steady and long-lived sources}} \\
\addlinespace[4pt]
Galactic center &
Sgr~A* vicinity / central molecular zone ($>100$~TeV) &
\citep{HESS:2016pst,HESS:2026xpv}. \\
\addlinespace[5pt]
Star-forming regions &
Cygnus Cocoon / Bubble ($2.5$~PeV);
Westerlund~1 ($\sim100$~TeV); Westerlund~2 ($\sim10$~TeV) &
\citep{LHAASO:2023uhj,hess2012,hess2018,Tibaldo:2026fzd}. \\
\addlinespace[5pt]
Supernova remnants &
G106.3+2.7 region ($570$~TeV); W51C ($\sim200$~TeV);
IC~443 ($\gtrsim30$~TeV);
RX~J1713.7$-$3946 ($\sim100$~TeV); RX~J0852.0$-$4622 / Vela~Jr.
($\sim 30$~TeV); Cassiopeia~A ($\sim10$~TeV); Tycho (a few TeV) &
\citep{2021Natur.594...33C,LHAASO:2024fym,Fang:2022uge,LHAASO:2025aoo,HESS:2007RXJ1713,HESS:2016wtt,LHAASO:2025xmn,VERITAS:2017qhy}. \\
\addlinespace[5pt]
Compact binaries: extended / offset emission &
SS~433 ($>100$~TeV); V4641~Sgr ($\sim800$~TeV);
Cygnus~X-1 ($\sim100$~TeV); MAXI~J1820+070 ($>100$~TeV);
GRS~1915+105 ($>100$~TeV) &
\citep{HAWC:2018gwz, HAWC:2024ysp, HESS:2024rlh, Alfaro:2024cjd,LHAASO:2024psv}. \\
\addlinespace[5pt]
Compact binaries: emission near the binary &
Cygnus~X-3 ($3.7$~PeV);
LS~5039 ($\sim200$~TeV) &
\citep{LHAASO:2025ysm,HAWC:2025vfk}. \\
\midrule
\multicolumn{3}{@{}l}{\textbf{Transient sources}} \\
\addlinespace[4pt]
Novae &
RS~Oph ($\sim1$~TeV); V906~Car ($\sim 40$~GeV);
T~CrB (---) &
\citep{HESS:2022qap,MAGIC:2022rmr,Aydi:2020znu,Sarmah:2025vxa,Aydi:2026gse}. \\
\addlinespace[5pt]
Supernovae &
Type~II-P and Type~IIn explosions (---) &
\citep{Murase:2017pfe,Fang:2020bkm,Murase:2023chr}. \\
\bottomrule
\end{tabularx}
\end{table*}